\documentclass[twocolumn,showpacs,prx,amsfonts,amsmath,amssymb,floatfix,groupedaddress,longbibliography]{revtex4-2}
\usepackage{color}
\usepackage{hhline}
\usepackage{mathrsfs}
\usepackage{graphicx}
\usepackage{dcolumn}
\usepackage{bm}
\usepackage{multirow}
\usepackage{booktabs}
\usepackage{afterpage}
\usepackage{amsmath}
\usepackage{amssymb}
\usepackage{mathcomp}

\newcommand{\cL}{\mathcal{L}}
\newcommand{\cA}{\mathcal{A}}
\newcommand{\cB}{\mathcal{B}}
\newcommand{\cW}{\mathcal{W}}
\newcommand{\cK}{\mathcal{K}}
\newcommand{\cF}{\mathcal{F}}

\begin{document}

\title{Curvature of the superconducting density matrix functional from the Eliashberg self-energy}

\author{Ryosuke Akashi$^{1}$}
\thanks{ryosuke.akashi@keio.jp}
\affiliation{$^1$Department of Applied Physics and Physico-Informatics, Keio University, Hiyoshi, Kohoku-ku, Yokohama, Kanagawa, 3-14-1, Japan}

\date{\today}
\begin{abstract}
 Relating the one-particle Green's function to density matrix functionals has been a recurring theme in many-body theory. In thermal equilibrium, the time-dependent Green's function may be seen as a redundant intermediate variable for the density matrix functional, and it should be possible to embed its effect in a formally static formula by appropriate elimination of the temporal dimension. We demonstrate such a formulation for the total free-energy curvature with respect to the anomalous part of the superconducting density matrix around the normal state. The elimination takes the form of a Schur complement, whose second term expresses how the internal temporal profile of pair amplitude relaxes at fixed equal-time pair density; this term carries the retardation effect. The resulting formula is independent of the choice of the Kohn-Sham reference system, requires no self-consistency beyond the normal state, and is evaluated with only the interacting normal-state Green's function and the four-point pairing vertex. The temperature at which its lowest eigenvalue vanishes is the superconducting transition temperature and the corresponding eigenvector gives the critical mode of the pair fluctuation. Using the formula, we assess the model exchange-correlation kernels in the superconducting density functional theory which were constructed with reference to the Migdal-Eliashberg theory for phonon-mediated superconductors. The present result serves as a firm basis for developing density matrix functionals with ``Green's function accuracy.''
\end{abstract}

\maketitle

\section{Introduction}
Density functional theories rest on the statement that the thermal equilibrium state is uniquely specified by a static density~\cite{Hohenberg1964,Mermin1965}.
The statement survives the extension to the one-body reduced density matrix~\cite{Gilbert1975} and to superconductors, where the anomalous (pair) density $\chi(\mathbf r,\mathbf r')=\langle\psi_\uparrow(\mathbf r)\psi_\downarrow(\mathbf r')\rangle$ is added to the basic variables~\cite{Oliveira1988,Luders2005,Schmidt2019}.
All the many-body effects are then encoded in a universal functional $\cF[\gamma,\chi]$ of the static densities, which exists irrespective of any Kohn-Sham (KS~\cite{Kohn-Sham1965}) reference system.
Its explicit form is, however, unknown, and no algebraic route is available to construct its approximations systematically.
Practical functionals are therefore modeled, often with reference to another theory.

The Green's function method~\cite{FetterWalecka_textbook} offers the opposite situation.
Approximations can be systematically constructed by diagrams, and the dynamics of quasiparticles is explicitly described with the time (or frequency) variable.
For phonon-mediated superconductors, the Eliashberg theory~\cite{Eliashberg1960,Carbotte1990} describes the retarded phonon-mediated attraction, the screened Coulomb repulsion, and the quasiparticle renormalization as the frequency structure of the self-energy.
To describe the equilibrium state, however, the time variable is redundant:
the order parameter is an equal-time quantity, and the density functional theories assure that the equilibrium physics is fixed by static densities alone.
This raises a basic question:
\textit{How does a static density functional encode the exchange and correlations that the Green's function theory describes through the intermediate temporal degrees of freedom?}

Connecting density functionals to Green's functions has a long history. The Galitskii-Migdal formula~\cite{Galitskii1958} expresses the ground-state energy in terms of the one-particle Green's function and has also been used to analyze the exchange-correlation energy of DFT~\cite{Sham1985, Crisostomo2024}. Starting from the KS system, G\"orling and Levy~\cite{Gorling1993} expanded the correlation energy in powers of the electron-electron coupling strength while keeping the ground-state density fixed. The Sham-Schl\"uter connection~\cite{ShamSchluter1983,Sham1985} relates the exchange-correlation potential to the self-energy, and varying its linearized form yields an equation for the exchange-correlation kernel of time-dependent DFT~\cite{vonBarth2005,Hellgren2008,Hellgren2013}. Bl\"ochl, Pruschke, and Potthoff~\cite{Blochl2013} formulated the reduced density matrix functional as the stationary value of a Luttinger-Ward-type functional~\cite{LuttingerWard1960} at fixed one-body density matrix.

For superconductivity, the relevant quantity is the free-energy curvature with respect to \(\chi\), $\delta^{2}\cF/\delta\chi^{\ast}\delta\chi$, around the normal state \(\chi=0\). One route to this quantity starts from perturbation theory about the KS system~\cite{Gorling1993}. In superconducting density functional theory (SCDFT), L\"uders \textit{et al.}~\cite{Luders2005, Marques2005} obtained the Hartree-exchange-correlation contribution to this curvature by differentiating the perturbative free energy and used it to construct the linearized gap equation. In superconducting reduced density matrix functional theory (SCRDMFT), Schmidt \textit{et al.}~\cite{Schmidt2019} derived the corresponding gap equation by extending the Sham-Schl\"uter connection. Formulations along this line generally introduce the reference KS-Bogoliubov de Gennes system~\cite{Oliveira1988} and ultimately approximate the interacting Green's function by the KS one~\cite{Schmidt2019} or modified model one~\cite{Sanna2020}. In quantum chemistry, the corresponding second-order derivative of the exchange-correlation energy enters the adiabatic particle-particle response kernel~\cite{Peng2014} in the normal state. The frequency-dependent pair response has been used to calculate excitation energies~\cite{Jin2017} and, via the adiabatic connection, the ground-state correlation energy~\cite{vanAggelen2013}.

The full curvature is the inverse of the static pair susceptibility. The latter diverges at the superconducting transition~\cite{Thouless1960}. In thermal equilibrium, the anomalous Green's function induced by a static pair field retains a dependence on the relative imaginary time, whereas the anomalous density $\chi$ is determined by its equal-time component, or equivalently the sum of its frequency components. Liu \textit{et al.}~\cite{Liu2020} related the inverse anomalous response to the effective pairing interaction while retaining the frequency dependence. Yuzbashyan and Altshuler analyzed stationary points of the Eliashberg free energy as a functional of the frequency profile of the normal and anomalous Green's functions~\cite{Yuzbashyan2022}. Marie \textit{et al.}, in the context of quantum chemistry, derived the pairing vertex from the anomalous self-energy~\cite{MarieHedin} and contracted the particle-particle Bethe-Salpeter equation to equal-time pairs~\cite{MarieBSE}. The resulting kernel still depends on the unknown two-particle propagator, which they replaced by an antisymmetrized product of one-particle propagators~\cite{MarieBSE}. Can one eliminate the relative frequency at fixed \(\chi\) without further approximation once the self-energy functional is specified?

A direct evaluation of the curvature would provide a stringent test of how well superconducting density functionals reproduce the Eliashberg theory~\cite{Luders2005, Marques2005, Sanna2020}. Our recent benchmark for the uniform electron gas coupled to Einstein phonons~\cite{Akashi2022, Akashi2026} revealed discrepancies in the transition temperature \(T_{\rm c}\) in the strong-coupling regimes. Even exact agreement in \(T_{\rm c}\) establishes only that the lowest eigenvalue of \(\delta^2\mathcal F/\delta\chi^*\delta\chi\) vanishes at the same temperature. Two theories can still predict different critical modes and different responses to static pair fields above \(T_{\rm c}\). What a density functional should inherit from a given many-body approximation is this curvature as a whole.

In this paper, we derive an explicit, KS-free expression of the curvature of the universal functional with respect to the anomalous density around the normal state.
The input is the normal-state Green's function and the pairing vertex derived from a given approximate self-energy functional.
The key observation is that the equal-time $\chi$ does not determine the frequency profile of the pair amplitude:
a given variation of $\chi$ is realized by infinitely many frequency profiles, among which the static pair field selects one.
Eliminating these hidden degrees of freedom, we find that the curvature is a Schur complement.
Its first term is the curvature with a fixed frequency profile, and the second term is the reduction of the curvature due to the relaxation of the pair amplitude along the frequency axis with $\chi$ fixed.
This second term is how the retardation enters the static functional.
The expression does not depend on how the frequency profile is parametrized, involves neither the inverse problem of finding the field that reproduces a given $\chi$ nor an additional self-consistency beyond the normal-state calculation, and remains finite at $T_{\rm c}$ where the pair susceptibility diverges.
Applying it with the Eliashberg self-energy to the uniform electron gas with Einstein phonons, we reproduce the Eliashberg $T_{\rm c}$ from the zero eigenvalue of the curvature, and we compare the curvature with those implied by the existing SCDFT functionals, showing that they can reproduce $T_{\rm c}$ while misrepresenting the curvature.

The rest of the paper is organized as follows.
In Sec.~\ref{sec:theory}, we formulate the curvature and its Schur-complement expression.
In Sec.~\ref{sec:application}, we apply the formula to the uniform electron gas.
Section~\ref{sec:summary} summarizes the paper. Proofs and supplementary analyses are given in the Appendices.

\section{Theory}\label{sec:theory}

\subsection{Universal functional and its curvature}

We consider electrons under a nonlocal normal field $V_\sigma(\mathbf r,\mathbf r')$ and a static anomalous (pair) field $J(\mathbf r,\mathbf r')$,
\begin{eqnarray}
  H=h+\sum_{\sigma}\!\int\! d\mathbf r d\mathbf r'\, V_\sigma(\mathbf r,\mathbf r')\psi^{\dagger}_{\sigma}(\mathbf r)\psi_{\sigma}(\mathbf r')
  \nonumber \\
  -\int\! d\mathbf r d\mathbf r' \left[J(\mathbf r,\mathbf r')\psi^{\dagger}_{\downarrow}(\mathbf r')\psi^{\dagger}_{\uparrow}(\mathbf r)+{\rm h.c.}\right],
  \label{eq:H}
\end{eqnarray}
where $h$ contains the electron kinetic energy, the Coulomb interaction, and the phonon Hamiltonian together with the electron-phonon coupling, while the normal field $V_\sigma(\mathbf r,\mathbf r')$ includes the potential from the ions at their equilibrium positions.
The grand potential at temperature $T=1/\beta$, $\Omega[V,J]=-T\ln{\rm Tr}\,e^{-\beta H}$, generates the normal and anomalous density matrices, $\gamma_\sigma(\mathbf r,\mathbf r')=\langle\psi^{\dagger}_{\sigma}(\mathbf r)\psi_{\sigma}(\mathbf r')\rangle$ and $\chi(\mathbf r,\mathbf r')=\langle\psi_{\uparrow}(\mathbf r)\psi_{\downarrow}(\mathbf r')\rangle$, through $\delta\Omega/\delta J=-\chi^{\ast}$ and its normal counterpart.
The Legendre transform
\begin{eqnarray}
  \cF[\gamma,\chi]=\Omega-\sum_\sigma\!\int\! d\mathbf r d\mathbf r'\, V_\sigma(\mathbf r,\mathbf r')\gamma_\sigma(\mathbf r,\mathbf r')
  \nonumber \\
  +\int\! d\mathbf r d\mathbf r' \left[J(\mathbf r,\mathbf r')\chi^{\ast}(\mathbf r,\mathbf r')+{\rm c.c.}\right]
\end{eqnarray}
is the universal functional of SCRDMFT~\cite{Schmidt2019}, which satisfies
\begin{eqnarray}
  \frac{\delta\cF}{\delta\chi^{\ast}(\mathbf r,\mathbf r')}=J(\mathbf r,\mathbf r').
  \label{eq:dFdchi}
\end{eqnarray}
The object of this paper is its curvature in the normal state ($\chi=0$),
\begin{eqnarray}
  \cK\equiv\left.\frac{\delta^{2}\cF}{\delta\chi^{\ast}\delta\chi}\right|_{\chi=0}=\frac{\delta J}{\delta\chi},
  \label{eq:K}
\end{eqnarray}
namely the inverse of the static pair susceptibility.
Because of the $U(1)$ symmetry of the normal state, $\gamma$ changes only in the second order of $J$, so that $\cK$ is a linear-response quantity of the anomalous sector alone with the normal state fixed.
The normal state becomes unstable when $\cK$ acquires a zero eigenvalue, which defines $T_{\rm c}$.
Note that $\cK$ is defined without any reference system;
the KS decomposition is discussed in Sec.~\ref{sec:KS}.

Within the Baym-Kadanoff framework~\cite{BaymKadanoff1961,Baym1962}, $\Omega$ is evaluated with an approximate Nambu self-energy $\boldsymbol{\Sigma}[\boldsymbol{G},W]$~\cite{Gorkov,Nambu} derived from a Luttinger-Ward functional, where $\boldsymbol{G}$ is the Nambu Green's function and $W$ is the effective interaction between electrons, so that the corresponding $\cF$ and $\cK$ are thermodynamically consistent with the chosen self-energy. The interaction $W$ is in principle derived from $h$ by tracing out the phonons and summing up the polarization diagrams, so that it is itself a functional of $\boldsymbol{G}$~\cite{Hedin1965,Giustino2017}. In practice, $W$ is often fixed, as in standard first-principles Eliashberg calculations~\cite{Margine2013,Sano2016,Sanna2018,Akashi2026} and in Sec.~\ref{sec:application} below; the thermodynamic consistency then holds for the model in which $W$ acts as a fixed, generally retarded, interaction.
The formulation below applies to either case. Our aim is to express $\cK$ with the {\it normal-state} Green's function of the chosen approximation. 

\subsection{Linear response of the pair amplitude}

The anomalous Green's function $F(\mathbf r\tau,\mathbf r'0)=-\langle T_\tau\psi_\uparrow(\mathbf r\tau)\psi_\downarrow(\mathbf r'0)\rangle$ gives $\chi(\mathbf r,\mathbf r')=-F(\mathbf r0^{-},\mathbf r'0)$.
To the linear order in the anomalous quantities, the Nambu-Dyson equation gives
\begin{eqnarray}
  \delta F=-G\left(\delta\phi+E\delta J\right)\bar{G}
  \label{eq:dF}
\end{eqnarray}
for any self-energy approximation, where $G$ and $\bar{G}$ are the normal-state particle and hole propagators [$\bar{G}(i\omega)=[G(i\omega)]^{\dagger}$ for time-reversal symmetric systems without spin-orbit coupling], $\phi$ is the anomalous self-energy, and the operator $E$ embeds the static field into the space-time representation, $(EJ)(\mathbf r\tau,\mathbf r'\tau')=\delta(\tau-\tau')J(\mathbf r,\mathbf r')$.
The anomalous self-energy responds as $\delta\phi=\cW\,\delta F$ with the pairing vertex $\cW\equiv(\delta\phi/\delta F)|_{\chi=0}$ of the chosen approximation.
In the Eliashberg theory with the Migdal approximation~\cite{Migdal}, $\phi=W\circ F$ with $\circ$ being the Hadamard (elementwise) product in the $\mathbf r\tau$ representation, and $\cW$ is the Hadamard multiplication by the interaction $W$.

It is convenient to work with the total anomalous field
\begin{eqnarray}
  \delta u\equiv E\delta J+\delta\phi ,
\end{eqnarray}
which plays the role of the gap function. We also define two-sided operators acting on spacetime, $\cB$ and $\cA$, as
\begin{eqnarray}
  \cB X\equiv GX\bar{G}, \qquad \cA\equiv\cB+\cB\cW\cB,
\end{eqnarray} 
for any two-point quantity $X$. Equation~(\ref{eq:dF}) then reads $\delta F=-\cB \delta u$ and the self-energy relation $\delta u=E\delta J-\cW\cB \delta u$ yields
\begin{eqnarray}
  \cA \delta u = \cB E\,\delta J.
    \label{eq:Au}
\end{eqnarray}
In what follows we assume that $\cB$ and $\cW$ are self-adjoint. This holds in the uniform system treated below, where $\cB$ is the multiplication by $|G(\mathbf k,i\omega)|^{2}$, and $\cW$ is symmetric for self-energies derived from a Luttinger-Ward functional.\footnote{Without this assumption, one introduces companion operators $\hat R$ and $\hat V$ satisfying $E^{\dagger}\cB^{\dagger}\hat R=I$ and $E^{\dagger}\cB^{\dagger}\hat V=0$, and replaces $R^{\dagger}$ and $V^{\dagger}$ in Eqs.~(\ref{eq:block}) and (\ref{eq:main}) by $\hat R^{\dagger}$ and $\hat V^{\dagger}$. Property (ii) below then has to be modified accordingly.}

The variation of the anomalous density is extracted by the restriction operator $\cL$, which takes the equal-time component, $\cL X({\bf r}\tau,{\bf r}'0)=(\cL X)({\bf r},{\bf r}')=X({\bf r}0^{-},{\bf r}'0)$:
\begin{eqnarray}
  \delta\chi=\cL\cB \delta u .
  \label{eq:chi}
\end{eqnarray}
The operator $\cL$ is the adjoint of the embedding, $\cL=E^{\dagger}$, and acts as the frequency sum in Matsubara frequency representation. Our key observation is that the embedding of static fields into spacetime and the extraction of equal-time components can be treated as linear operators, $E$ and $\cL$. The map $\cL\cB$ then has a large kernel, which consists of the frequency profiles of $\delta u$ that leave $\delta\chi$ unchanged.

Equations~(\ref{eq:Au}) and (\ref{eq:chi}) define $\delta\chi=\Pi\,\delta J$ with $\Pi=E^{\dagger}\cB \cA^{-1}\cB E$.
The field $\delta u$ depends on frequency even though $\delta J$ is static, but all its frequency components are determined by $\delta J$:
the map $\delta J\mapsto \delta u$ has the rank of the space of $\chi$ at most.
The frequency profile is therefore a hidden variable that can be eliminated, which we do next.

\subsection{Schur-complement expression}\label{sec:schur}
We introduce two embedding operators $R$ and $V$ that satisfy
\begin{eqnarray}
  E^{\dagger}\cB R=I,\qquad E^{\dagger}\cB V=0,
  \label{eq:RV}
\end{eqnarray}
and expand the gap function as
\begin{eqnarray}
  \delta u=R\,\delta\chi+V\delta\zeta .
  \label{eq:u}
\end{eqnarray}
$R$ assigns a chosen frequency profile to a given $\delta\chi$, and the columns of $V$ span the profiles that do not change $\delta\chi$;
the coefficients $\delta\zeta$ describe the relaxation of the pair amplitude along the frequency axis at fixed $\delta\chi$. Both operators are assumed to respect the spatial symmetry of the system. Owing to Eq.~(\ref{eq:RV}), Eq.~(\ref{eq:chi}) is satisfied identically, and the self-adjointness of $\cB$ gives $R^{\dagger}\cB E=I$ and $V^{\dagger}\cB E=0$.
Projecting Eq.~(\ref{eq:Au}) with $R^{\dagger}$ and $V^{\dagger}$, we obtain
\begin{eqnarray}
  \begin{pmatrix}
    A_{00} & A_{0c}\\
    A_{c0} & A_{cc}
  \end{pmatrix}
  \begin{pmatrix}
    \delta\chi\\ \delta\zeta
  \end{pmatrix}
  =
  \begin{pmatrix}
    \delta J\\ 0
  \end{pmatrix},
  \label{eq:block}
\end{eqnarray}
with $A_{00}=R^{\dagger}\cA R$, $A_{0c}=R^{\dagger}\cA V$, $A_{c0}=V^{\dagger}\cA R$, and $A_{cc}=V^{\dagger}\cA V$.
The static field acts only on the first row.
Eliminating $\delta\zeta$, we reach the main result
\begin{eqnarray}
  \cK=\frac{\delta J}{\delta\chi}=A_{00}-A_{0c}A_{cc}^{-1}A_{c0}\equiv\mathcal{S}[\mathcal{A}],
  \label{eq:main}
\end{eqnarray}
where $\mathcal{S}$ denotes the Schur complement induced from the definition of the embedding and restriction operations
\begin{eqnarray}
\mathcal{S}[\mathcal{O}]\equiv R^{\dagger}\mathcal{O}R-R^{\dagger}\mathcal{O}V\left(V^{\dagger}\mathcal{O}V\right)^{-1}V^{\dagger}\mathcal{O}R
.
  \label{eq:Schur}
\end{eqnarray}
This is an explicit, self-energy-based expression for the inverse static pair susceptibility $\Pi^{-1}$. A general relation between the free-energy curvature and the inverse response was derived by Yokota \textit{et al.}~\cite{Yokota2021} in an effective-action formulation involving two-time pairing densities. Similar Schur-complement structures arise in renormalization approaches to the linearized gap equation, where high-frequency degrees of freedom are eliminated to obtain an effective low-frequency problem~\cite{RietschelSham1983,Chubukov2019}. The present reduction retains the equal-time anomalous density, which incorporates contributions from all Matsubara frequencies.

Equation~(\ref{eq:main}) has the following properties.
(i) It is independent of the choice of $R$ and $V$.
The replacement $R\to R+VC$ and $V\to VM$ with arbitrary $C$ and invertible $M$, which exhausts the freedom allowed by Eq.~(\ref{eq:RV}) when $V$ spans the whole kernel of $E^{\dagger}\cB$, leaves Eq.~(\ref{eq:main}) unchanged, as is confirmed by direct substitution (Appendix~\ref{app:invariance}).
(ii) It has a variational meaning.
Since Eqs.~(\ref{eq:Au}) and (\ref{eq:chi}) are the stationarity conditions of the quadratic form of $\delta u$ on the right-hand side below under the constraint $E^{\dagger}\cB \delta u=\delta\chi$, with $\delta J$ being the Lagrange multiplier, we have
\begin{eqnarray}
  &&\int\! d\mathbf r d\mathbf r'\,\delta\chi^{\ast}(\mathbf r,\mathbf r')\,(\cK\delta\chi)(\mathbf r,\mathbf r')
  \nonumber \\
  &&=\mathop{\rm stat}_{\delta u:\,E^{\dagger}\cB \delta u=\delta\chi}
  \int\! d\mathbf r d\mathbf r'\!\int_{0}^{\beta}\! d\tau
  \nonumber \\
  &&\qquad\times\,\delta u^{\ast}(\mathbf r\tau,\mathbf r'0)\,(\cA\delta u)(\mathbf r\tau,\mathbf r'0),
  \label{eq:variational}
\end{eqnarray}
where we have used the time-translation invariance to fix the second time argument. The second-order free energy for a given $\delta\chi$ is thus obtained by optimizing the frequency profile of the gap function at fixed $\delta\chi$.
This is the quadratic-order counterpart of the constrained stationary principle of Ref.~\cite{Blochl2013}, here extended to the anomalous sector.
When $A_{cc}$ is positive definite, the stationary point is the minimum, and the Schur term in Eq.~(\ref{eq:main}) always lowers the curvature from $A_{00}$.
(iii) It is finite at $T_{\rm c}$.
The susceptibility $\Pi=\cK^{-1}$ diverges at $T_{\rm c}$, whereas Eq.~(\ref{eq:main}) requires only the inversion of $A_{cc}$ in the complement space.
The condition $\cK\chi=0$ with $\chi\neq0$ is equivalent to the linearized Eliashberg equation $\delta u=-\cW\cB \delta u$ having a solution with a nonzero equal-time component;
odd-frequency solutions, for which $\chi=0$, are not captured by the present variable.
(iv) No inverse problem ($\delta \chi$ to $\delta u$) has to be solved.
Since $\cK$ is evaluated at the equilibrium normal state, the inputs are the self-consistent normal-state $G$ and the vertex $\cW$, and Eq.~(\ref{eq:main}) is a linear-algebraic operation on top of them.

For time-reversal symmetric cases, we may take $R\propto E$. This yields $R^{\dagger}\mathcal{B}V=0$ and then we may reasonably separate Eq.~(\ref{eq:main}) into diagonal and nondiagonal components as
\begin{eqnarray}
  && \hspace{30pt}\mathcal{K}=\mathcal{K}^{\rm d}+\mathcal{K}^{\rm nd},\\
  &&\mathcal{K}^{\rm d}=\mathcal{S}[\mathcal{B}],\ \  \mathcal{K}^{\rm nd}=\mathcal{S}[\mathcal{A}]-\mathcal{S}[\mathcal{B}]
\end{eqnarray}
Here diagonal/nondiagonal refers to the spatial representation that diagonalizes $\mathcal{B}$ (or equivalently $G(\tau)$), labeled by $n$. In the uniform system addressed below, $n$ corresponds to the wavenumber ${\bf k}$. In such a representation, we immediately find $\mathcal{K}^{\rm d}=R^{\dagger}\mathcal{B}R\propto \delta_{nn'}$ whereas $\mathcal{K}^{\rm nd}$ cannot generally be factorized with $\delta_{nn'}$ if $\mathcal{W}$ is nondiagonal. This separation is natural in that $\mathcal{K}^{\rm d}$ collects all the contributions that do not involve $\mathcal{W}$; the explicit forms for the uniform system are given in Sec.~\ref{sec:application}.

\subsection{Relation to the Kohn-Sham decomposition}\label{sec:KS}

In the SCRDMFT~\cite{Schmidt2019} (SCDFT~\cite{Luders2005}), the reference KS system reproduces $\gamma$ (electron density $n$) and $\chi$ with a noninteracting Hamiltonian containing a nonlocal (local) normal potential $v_{\rm KS}$ and a nonlocal pair potential $\Delta_{\rm KS}$.
Applying Eq.~(\ref{eq:main}) to it with $\cW=0$ and $G\to G_{\rm KS}$, the stationary profile in Eq.~(\ref{eq:variational}) is static and
\begin{eqnarray}
  \cK_{\rm s}=\frac{\delta\Delta_{\rm KS}}{\delta\chi}=\left(E^{\dagger}\cB_{\rm KS}E\right)^{-1},
\end{eqnarray}
with $\cB_{\rm KS}$ defined using the Kohn-Sham normal-state propagator $G_{\rm KS}$ as
\begin{eqnarray}
  \cB_{\rm KS}X=G_{\rm KS}X\bar{G}_{\rm KS}.
\end{eqnarray}
The Hartree-exchange-correlation kernel then follows as $\delta^{2}\cF_{\rm Hxc}/\delta\chi^{\ast}\delta\chi=\cK-\cK_{\rm s}$, and the linearized gap equation $\Delta_{\rm KS}=-(\cK-\cK_{\rm s})\chi[\Delta_{\rm KS}]$ is equivalent to $\cK\chi=0$.
The KS decomposition thus depends on the definition of the reference system, whereas $\cK$ itself does not.

\subsection{Uniform system}\label{sec:uniform}
In the uniform system, two-point functions are diagonal in the wavenumber ${\bf k}$. The operator $\cB$ is diagonal, $B(\mathbf k,i\omega)=|G(\mathbf k,i\omega)|^{2}$, and $\cA$ reads
\begin{eqnarray}
  \cA_{\mathbf k\mathbf k';\omega\omega'}
  &=&B(\mathbf k,i\omega)\frac{\delta_{\mathbf k\mathbf k'}\delta_{\omega\omega'}}{T}
  \nonumber \\
  &&+B(\mathbf k,i\omega)W(\mathbf k-\mathbf k',i\omega-i\omega')
  \nonumber \\
  &&\times B(\mathbf k',i\omega'),
\end{eqnarray}
which acts on $\delta u$ as $(\cA \delta u)(\mathbf k,i\omega)=T\sum_{\mathbf k'\omega'}\cA_{\mathbf k\mathbf k';\omega\omega'}\delta u(\mathbf k',i\omega')$.
The embedding operators $R$ and $V$ are diagonal in $\mathbf k$ and act as multiplication by functions of frequency; $R=V_0(\mathbf k,i\omega)$ and $V=\left(V_1(\mathbf k,i\omega),V_2(\mathbf k,i\omega),\cdots \right)$, respectively, with
\begin{eqnarray}
  T\sum_{\omega}B(\mathbf k,i\omega)V_{a}(\mathbf k,i\omega)=\delta_{a0}.
  \label{eq:basis_cond}
\end{eqnarray}
The blocks in Eq.~(\ref{eq:main}) are
\begin{eqnarray}
  [A_{aa'}]_{\mathbf k\mathbf k'}
  &=&T^{2}\sum_{\omega\omega'}V^{\ast}_{a}(\mathbf k,i\omega)
  \nonumber \\
  &&\times\cA_{\mathbf k\mathbf k';\omega\omega'}\,V_{a'}(\mathbf k',i\omega'),
\end{eqnarray}
where $a=0$ and $a\geq1$ correspond to the indices $0$ and $c$, respectively.

\subsubsection*{Representation of embedding operators}
Here we limit ourselves to spin-singlet, even-parity pairing, for which $\delta u$ is even in $\omega$. A convenient choice is a constant $V_0(\mathbf k,i\omega)= 1/b_{0}(\mathbf k)$, which aligns with the setting $R\propto E$ and accommodates a frequency-independent component of the gap function arising from the static Coulomb interaction, and decaying parts of $V_{a\geq1}$ constructed from the intermediate-representation basis functions $u_l(i\omega)$~\cite{Shinaoka2017,Shinaoka2022,Li-Wallerberger2020}:
\begin{eqnarray}
  V_a(\mathbf k,i\omega)=\frac{v_a(\mathbf k,i\omega)}{\sqrt{T\sum_{\omega'}B(\mathbf k,i\omega')|v_a(\mathbf k,i\omega')|^{2}}},
\end{eqnarray}
with $v_1=u_1-b_1/b_0$ and $v_a=u_{2a-1}-(b_{2a-1}/b_{2a-3})u_{2a-3}$ for $a\geq2$, where $b_0(\mathbf k)=T\sum_{\omega}B(\mathbf k,i\omega)$ and $b_l(\mathbf k)=T\sum_{\omega}B(\mathbf k,i\omega)u_{l}(i\omega)$.
These satisfy Eq.~(\ref{eq:basis_cond}). Only the IR basis functions even in $\omega$ (odd $l$) are used. The complement space is then complete when the number of $V_{a\geq1}$ reaches that of the non-negative frequency points minus one;
in practice, its truncation is the only approximation in evaluating Eq.~(\ref{eq:main}), and convergence with respect to it is examined in Sec.~\ref{sec:application}.

\section{Application to a uniform electron model}\label{sec:application}
We apply the derived curvature formula to a simple and calculable model for phonon-mediated superconductors: the uniform electron gas with Einstein phonons~\cite{Akashi2022,Akashi2026}. This system is defined by the noninteracting Green's function $G_{0}({\bf k},i\omega)$, phonon-mediated attraction $W_{\rm ph}({\bf q},i\nu)$ and
screened electron-electron Coulomb interaction $W_{\rm C}({\bf q},i\nu)$. These are modeled as
\begin{eqnarray}
  W_{\rm ph}({\bf q},i\nu)
  &=&-A\theta(k_{\rm D}-q)\frac{2\omega_{\rm E}}{\nu^2 + \omega_{\rm E}^2}, \nonumber \\
  A&=&\lambda\frac{\pi^2 \omega_{\rm E}}{k_{\rm F}}{\rm max}\left[1,(2k_{\rm F}/k_{\rm D})^2\right], \\
  W_{\rm C}({\bf q},i\nu)
  &=&\frac{V_{\rm C}(q)}{\varepsilon_{\rm RPA}(q,i\nu=0)},
\end{eqnarray}
where $k_{\rm F}$, $V_{\rm C}(q)$, and $\varepsilon_{\rm RPA}(q,i\nu=0)$ denote the Fermi wavenumber, bare Coulomb interaction and dielectric function with the random-phase approximation, respectively. Four parameters control the system: Wigner-Seitz radius $r_{\rm s}$, electron-phonon coupling strength $\lambda$, Einstein phonon frequency $\omega_{\rm E}$, and Debye wavenumber for phonons $k_{\rm D}$. See Ref.~\cite{Akashi2026} for their detailed definitions. The Migdal-Eliashberg (ME) approximation~\cite{Migdal,Eliashberg1960} is applied: The normal self-energy consists of the phonon-mediated part in the Migdal approximation, and the screened Coulomb interaction is approximated as static, $W_{\rm C}({\bf q},i\nu)\approx W_{\rm C}({\bf q},0)$, and enters only the anomalous self-energy, $\phi=(W_{\rm ph}+W_{\rm C})\circ F$; the static screened exchange in the normal self-energy is neglected, as in standard first-principles Eliashberg calculations. The interacting Green's function is calculated self-consistently via the Dyson equation while $W_{\rm ph}$ and $W_{\rm C}$ are fixed.

Since our focus is on the curvature around the non-superconducting solution $\chi=0$, we first calculate the normal-state Green's function and self-energy self-consistently at given temperatures. Using those, we calculate the total curvature Eq.~(\ref{eq:main}) as a matrix and monitor the lowest eigenvalue at varied temperatures. The temperature where the lowest eigenvalue becomes zero is specified to be the theoretical superconducting transition temperature $T_{\rm c}$. In the numerical analysis, we solely study the $s$-wave superconducting solution $\chi({\bf k})=\chi(k)$.

\subsection{Algebraic analysis}
According to the argument in Sec.~\ref{sec:schur}, the total free-energy curvature can be separated into the diagonal and nondiagonal parts as
\begin{eqnarray}
  \hspace{-20pt}\frac{\delta^2 \mathcal{F}}{\delta \chi^{\ast}({\bf k}) \delta \chi({\bf k}')}
  =
  \mathcal{K}^{\rm d}_{\bf k}\delta_{{\bf k}{\bf k}'}+\mathcal{K}^{\rm nd}_{{\bf k}{\bf k}'}
  .
\end{eqnarray}
The terms are given by
\begin{eqnarray}
  \mathcal{K}^{\rm d}_{\bf k}
  &=&T\sum_{\omega}V_{0}^{\ast}({\bf k},i\omega)|G({\bf k},i\omega)|^2 V_{0}({\bf k},i\omega)\nonumber \\
  &=&\frac{1}{b_{0}({\bf k})},
\end{eqnarray}
\begin{eqnarray}
  \mathcal{K}^{\rm nd}_{{\bf k}{\bf k}'}
  &=&
  W_{\rm stat}({\bf k}-{\bf k}')+U_{00;{\bf k}{\bf k}'}\nonumber \\
  &&-\sum_{{\bf k}_{1}{\bf k}_{2}}\sum_{cc'}U_{0c;{\bf k}{\bf k}_{1}}[g+U]^{-1}_{cc';{\bf k}_{1}{\bf k}_{2}}U_{c'0;{\bf k}_{2}{\bf k}'},
  \label{eq:Knd_uniform}
\end{eqnarray}
with 
\begin{eqnarray}
  U_{aa';{\bf k}{\bf k}'}&=&T^2\sum_{\omega_{1}\omega_{2}} W_{\rm dyn}({\bf k}-{\bf k}',i(\omega_{1}-\omega_{2})) \nonumber \\
  && \times V^{\ast}_{a}({\bf k},i\omega_{1})|G({\bf k},i\omega_{1})|^2 |G({\bf k}',i\omega_{2})|^2 V_{a'}({\bf k}',i\omega_{2}),\nonumber \\
  g_{cc';{\bf k}{\bf k}'}&=&T\sum_{\omega} V^{\ast}_{c}({\bf k},i\omega)|G({\bf k},i\omega)|^2 V_{c'}({\bf k},i\omega)\delta_{{\bf k}{\bf k}'}
\end{eqnarray}
and
\begin{eqnarray}
  W_{\rm dyn}({\bf k},i\nu)=W({\bf k},i\nu)-W_{\rm stat}({\bf k}).
\end{eqnarray}
The static interaction is defined as $W_{\rm stat}({\bf k})=\lim_{\nu\rightarrow \infty}W({\bf k},i\nu)$. These formulas clarify that (i) the diagonal factor $\mathcal{K}^{\rm d}_{\bf k}$ is dependent on the system's interaction only via the renormalized Green's function, (ii) the static part of the interaction $W_{\rm stat}({\bf k})$ enters $\mathcal{K}^{\rm nd}$ as the direct interaction, and that (iii) the dynamical part $W_{\rm dyn}({\bf k},i\nu)$ affects both $\mathcal{K}^{\rm d}$ and $\mathcal{K}^{\rm nd}$, directly in the latter and indirectly through $G$ in both. 

Since the normal self-energy contains only the phonon-mediated part, we can roughly evaluate $\mathcal{K}^{\rm d}_{\bf k}$: For small $\xi({\bf k})=k^2/2-\mu$, we use approximation $G({\bf k},i\omega)\approx\left[(1+\lambda)\left(i\omega-\xi({\bf k})/(1+\lambda)\right)\right]^{-1}$ and have
\begin{eqnarray}
  \hspace{-8pt}\mathcal{K}^{\rm d}_{\bf k}
  \approx \frac{(1+\lambda)^2}{g_{\beta}(\xi_{\lambda}({\bf k}))},
  \label{eq:Kd_low}
\end{eqnarray}
with 
\begin{eqnarray}
  \xi_{\lambda}({\bf k})\equiv\frac{\xi({\bf k})}{1+\lambda}, \ \ g_{\beta}(x) =  \frac{{\rm tanh}\left(\beta x/2\right)}{2x}.
\end{eqnarray}
On the other hand, for large $\xi({\bf k})$ we instead approximate $G({\bf k},i\omega)$ to be the non-interacting Green's function $G({\bf k},i\omega)\approx\left[i\omega-\xi({\bf k})\right]^{-1}$ and get 
\begin{eqnarray}
  \mathcal{K}^{\rm d}_{\bf k}
  \approx 2|\xi({\bf k})|.
  \label{eq:Kd_high}
\end{eqnarray}
For $\mathcal{K}^{\rm nd}$, the second term in Eq.~(\ref{eq:Knd_uniform}) yields
\begin{eqnarray}
  U_{00;{\bf k}{\bf k}'}&=&\frac{1}{b_{0}({\bf k})b_{0}({\bf k}')}T^2\sum_{\omega_{1}\omega_{2}} W_{\rm dyn}({\bf k}-{\bf k}',i(\omega_{1}-\omega_{2}))
  \nonumber \\
  &&
  \times |G({\bf k},i\omega_{1})|^2 |G({\bf k}',i\omega_{2})|^2 \nonumber \\
  &\approx&-\frac{\lambda}{4N(0)}\frac{\theta(k_{\rm D}-|{\bf k}-{\bf k}'|)}{g_{\beta}(\xi_{\lambda 1})g_{\beta}(\xi_{\lambda 2})}{\rm max}\left[1,(2k_{\rm F}/k_{\rm D})^2\right]\nonumber \\
  &&\times\frac{\sum_{\sigma_{1}\sigma_{2}}^{\pm 1}\sigma_{1}\sigma_{2}s_{\beta}(\omega_{\rm E}+\sigma_{1}|\xi_{\lambda 1}|+\sigma_{2}|\xi_{ \lambda 2}|)}{4|\xi_{\lambda 1}\xi_{\lambda 2}|s_{\beta}(\omega_{\rm E}){\rm cosh}(\frac{\beta|\xi_{\lambda 1}|}{2}){\rm cosh}(\frac{\beta|\xi_{\lambda 2}|}{2})}
  \label{eq:U00}
\end{eqnarray}
with $\xi_{\lambda 1}\equiv\xi_{\lambda}({\bf k})$, $\xi_{\lambda 2}\equiv\xi_{\lambda}({\bf k}')$ and $s_{\beta}(x)={\rm sinh}(\beta x/2)/(2x)$, respectively. Function $N(\xi)$ denotes the noninteracting DOS. Taking the angular average for ${\bf k}$ and ${\bf k}'$, the limiting value $\xi_{\lambda 1},\xi_{\lambda 2}, T\rightarrow 0$ amounts to $-\lambda/N(0)$. Note that this limit does not depend on whether $G$ or $G_{0}$ is used. Formal analysis of the third term of Eq.~(\ref{eq:Knd_uniform}) is left for future work.

\subsection{Numerical analysis}
\begin{table}[b]
  \caption{Superconducting transition temperature $T_{\rm c}$ (K) of the uniform electron gas with Einstein phonons, calculated with the ME approximation and with the SCDFT functionals LM2005 and SPG2020, without (Ph only) and with (Static Coulomb) the static screened Coulomb interaction. The values in the static Coulomb group are taken from Ref.~\cite{Akashi2026}. $k_{\rm D}=2^{1/3}k_{\rm F}$ throughout.}
  \label{tab:Tc}
  \begin{ruledtabular}
  \begin{tabular}{cccccc}
    & & & & \multicolumn{2}{c}{SCDFT} \\
    $r_s$ & $\lambda$ & $\omega_{\rm E}$ (K) & ME & LM2005 & SPG2020 \\
    \hline
    \multicolumn{6}{l}{Ph only} \\
    2.0 & 1.2 & 1000 & 139.0 & 130.6 & 135.5 \\
    5.0 & 0.6 & 300  & 17.0  & 12.9 & 18.6 \\
    \multicolumn{6}{l}{Static Coulomb} \\
    2.0 & 1.2 & 1000 & 93.5 & 56.4 & 76.1 \\
    5.0 & 0.6 & 300  & 5.2  & 1.9  & 5.3  \\
  \end{tabular}
  \end{ruledtabular}
\end{table}

\begin{figure}[t]
  \begin{center}
    \includegraphics[width=\columnwidth]{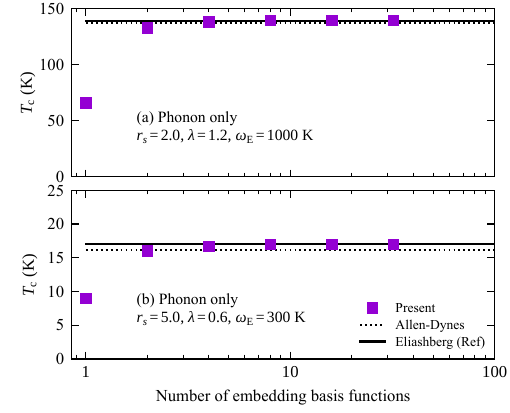}
  \end{center}
  \caption{Dependence of $T_{\rm c}$ determined from the zero of the lowest eigenvalue of the curvature $\cK$ [Eq.~(\ref{eq:main})] on the number of the embedding basis functions. (a) $r_s=2.0$, $\lambda=1.2$, and $\omega_{\rm E}=1000$~K; (b) $r_s=5.0$, $\lambda=0.6$, and $\omega_{\rm E}=300$~K. The screened Coulomb interaction $W_{\rm C}$ was neglected for both. The solid lines indicate $T_{\rm c}$ obtained by directly solving the linearized ME equation~\cite{Akashi2026}, and the dotted lines those from the Allen-Dynes formula~\cite{AllenDynes1975} with $\mu^{\ast}=0$.}
  \label{fig:Tc_basis_ph}
\end{figure}

Hereafter we study two cases, $\{r_{\rm s},\lambda, \omega_{\rm E}, k_{\rm D}\}=\{2.0, 1.2, 1000~{\rm K}, 2^{1/3}k_{\rm F}\}$ and $\{5.0, 0.6, 300~{\rm K}, 2^{1/3}k_{\rm F}\}$, representing strong and weak coupling, respectively. The common setting $k_{\rm D}=2^{1/3}k_{\rm F}$ means that each ion, coarse-grained to jellium, adds one valence electron to the system. The case of $k_{\rm D}=2.5k_{\rm F}$ is additionally examined in Appendix~\ref{app:Z_asym}. The $T_{\rm c}$ values calculated with the usual linearized ME equation~\cite{Akashi2026} are summarized in Table~\ref{tab:Tc}.
We first examine the convergence of $T_{\rm c}$ with respect to the number of the embedding basis functions $\{V_{0}, V_{1}, \cdots\}$. $T_{\rm c}$ is determined as the temperature at which the lowest eigenvalue of $\cK$ in Eq.~(\ref{eq:main}) vanishes. Throughout this subsection, we calculated $\cK$ using the normal Green's function calculated by the workflow in Ref.~\cite{Akashi2026}, where quantities are already expressed by the intermediate-representation basis functions rather than in Matsubara frequency. The numerical implementation was developed with the assistance of generative AI tools under the author's direction, as detailed in the AI Use Disclosure.

\begin{figure}[t]
  \begin{center}
    \includegraphics[width=\columnwidth]{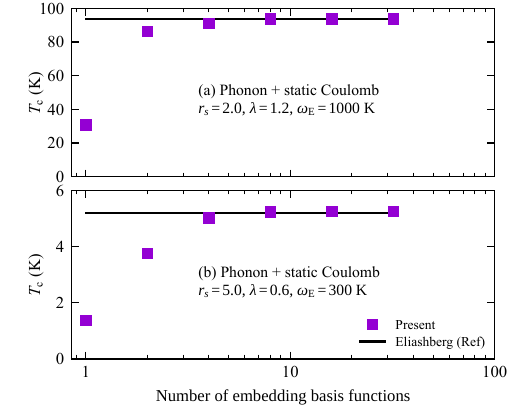}
  \end{center}
  \caption{Same as Fig.~\ref{fig:Tc_basis_ph}, but with the static screened Coulomb interaction included.}
  \label{fig:Tc_basis_coul}
\end{figure}

Figure~\ref{fig:Tc_basis_ph} shows the results without the Coulomb interaction. 
With a single basis function, $T_{\rm c}$ is about half of the ME value for the two cases. This setting corresponds to the neglect of the third term in Eq.~(\ref{eq:Knd_uniform}), and therefore the difference from the converged value measures the impact of the relaxation of the frequency profile. $T_{\rm c}$ rapidly increases with the number of basis functions. From about four functions on ($V=\{V_{1}, V_{2}, V_{3}\}$), it already agrees well with $T_{\rm c}$ obtained by directly solving the linearized ME equation for both cases. Figure~\ref{fig:Tc_basis_coul} shows the results with the static Coulomb interaction. The convergence is similar but slightly slower, indicating the importance of the frequency-relaxation term for the Coulomb effect. 

\begin{figure}[t]
  \begin{center}
    \includegraphics[width=\columnwidth]{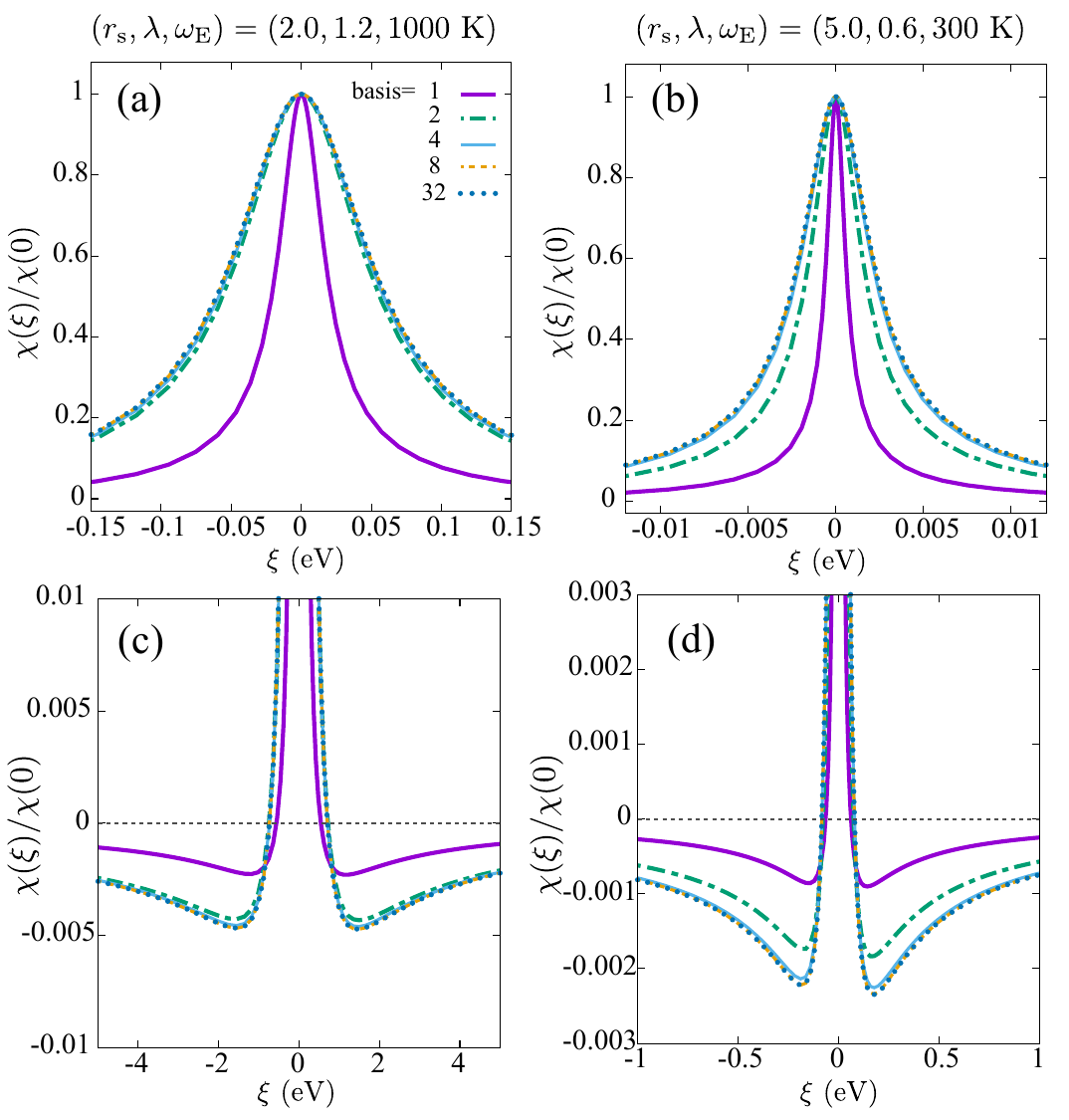}
  \end{center}
  \caption{Critical eigenmode $\chi(\xi)$ of the curvature $\cK$ at $T_{\rm c}$, normalized by its value at the Fermi level, $\chi(0)$, for different numbers of the embedding basis functions. The static Coulomb interaction is included. (a),(b) Low-energy region; (c),(d) wider energy range.}
  \label{fig:chi_converge}
\end{figure}

The fast convergence was also achieved for $\chi({\bf k})=\chi(\xi({\bf k}))\equiv\chi(\xi)$ as the critical eigenmode at $T_{\rm c}$ as shown for the case with the Coulomb interaction in Fig.~\ref{fig:chi_converge}. By increasing the basis functions the low-energy distribution of $\chi(\xi)$ monotonically broadens in energy, reflecting that higher-energy electrons join the pairing condensation. The converged $\chi(\xi)$ shows the sign inversion at $|\xi|\sim$ several $\omega_{\rm E}$, which reflects the retardation effect as seen in previous practices of SCDFT~\cite{Luders2005,Marques2005}. 

\begin{figure}[t]
  \begin{center}
    \includegraphics[width=\columnwidth]{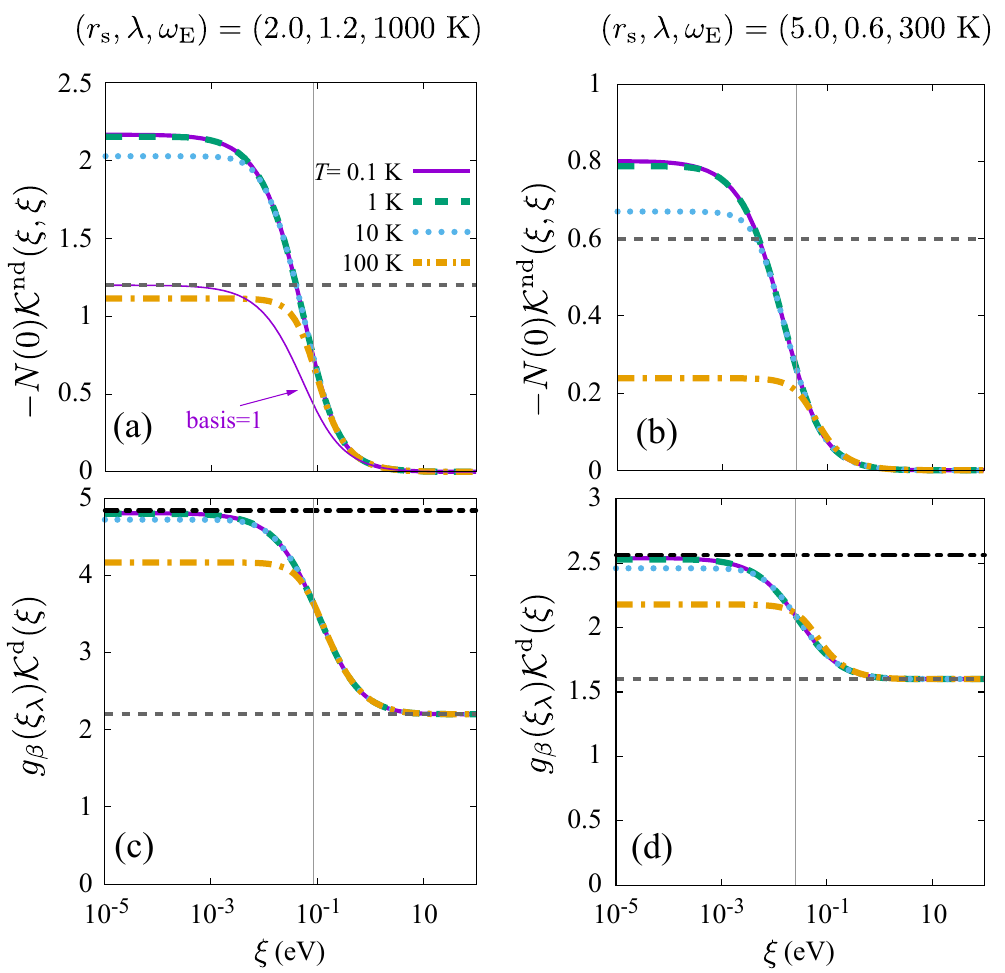}
  \end{center}
  \caption{Energy-averaged curvature components without the Coulomb interaction at $T=0.1$, 1, 10, and 100~K. (a),(b) The equal-energy values of the nondiagonal part, $-N(0)\mathcal{K}^{\rm nd}(\xi,\xi)$ [Eq.~(\ref{eq:Knd_avg})]. (c),(d) The diagonal part multiplied by $g_{\beta}(\xi_{\lambda})$ (see text). The horizontal dashed lines indicate $\lambda$ in (a),(b) and $1+\lambda$ in (c),(d), the dot-dashed lines $(1+\lambda)^2$, and the vertical lines $\omega_{\rm E}$. The thin curve labeled ``basis=1'' in (a) is obtained with a single basis function at $T=0.1$~K.}
  \label{fig:Kdiag_Z_T}
\end{figure}

We next analyze the energy-averaged kernels representing the $s$-wave pairing
\begin{eqnarray}
  \mathcal{K}^{\rm d}(\xi)=\frac{1}{N(\xi)}\sum_{\bf k}\delta(\xi-\xi({\bf k}))\mathcal{K}^{\rm d}_{\bf k},
\end{eqnarray}
\begin{eqnarray}
  &&\mathcal{K}^{\rm nd}(\xi,\xi')\nonumber \\
  &&=\frac{1}{N(\xi)}\frac{1}{N(\xi')}\sum_{{\bf k}}\sum_{{\bf k}'}\delta(\xi-\xi({\bf k}))\delta(\xi'-\xi({\bf k}'))\mathcal{K}^{\rm nd}_{{\bf k}{\bf k}'}. \nonumber \\
  \label{eq:Knd_avg}
\end{eqnarray}
In the present uniform system, $\mathcal{K}^{\rm d}_{\bf k}=\mathcal{K}^{\rm d}_{k}$ and $\mathcal{K}^{\rm nd}_{{\bf k}{\bf k}'}=\mathcal{K}^{\rm nd}_{k,k',|{\bf k}-{\bf k}'|}$ and then the averages are
\begin{eqnarray}
  \mathcal{K}^{\rm d}(\xi)&=&\mathcal{K}^{\rm d}_{k_{\xi}}, \\
  \mathcal{K}^{\rm nd}(\xi,\xi')&=&\frac{1}{2k_{\xi}k_{\xi'}}\int_{|k_{\xi}-k_{\xi'}|}^{k_{\xi}+k_{\xi'}}dQ\,Q\,\mathcal{K}^{\rm nd}_{k_{\xi},k_{\xi'},Q},
\end{eqnarray}
with $k_{\xi}=\sqrt{k_{\rm F}^2+2\xi}$ and $k_{\xi'}=\sqrt{k_{\rm F}^2+2\xi'}$, respectively.

As the screened static Coulomb interaction only enters $\mathcal{K}^{\rm nd}$ in the trivial form (see Eq.~(\ref{eq:Knd_uniform})), we here show only the phononic parts in Fig.~\ref{fig:Kdiag_Z_T}. Panels (a) and (b) display the equal-energy component of the energy-averaged $\mathcal{K}^{\rm nd}$, made dimensionless with factor $-N(0)$. At low temperature, the quantity has nonzero values within $|\xi|\lesssim \omega_{\rm E}$. The limiting value $\xi\rightarrow 0$ exceeds $\lambda$, but the enhancement factor depends on the model parameter setting. Note that the value with only one basis function for the embedding operators (no complement functions) converges to $\lambda$, as expected from Eq.~(\ref{eq:U00}). The enhancement in addition to this contribution by the third term of Eq.~(\ref{eq:Knd_uniform}) represents the enhanced effective coupling due to the optimization of the frequency profile of the anomalous field $\delta u$ that does not change $\delta \chi$; this is understood to represent the retardation effect, in a way apparently different from the usual ME theory where the screened Coulomb interaction is renormalized~\cite{Morel-Anderson,Pellegrini-Sanna}. In panels (c) and (d), the diagonal part $\mathcal{K}^{\rm d}(\xi)$ is plotted with factor $g_{\beta}(\xi_{\lambda})$ to cancel the temperature-sensitive factor in Eq.~(\ref{eq:Kd_low}). The low-temperature curve converges to $(1+\lambda)^2$, which confirms this asymptotic form. At high $\xi$, the value approaches $1+\lambda$, which is also expected from our asymptote Eq.~(\ref{eq:Kd_high}). Both nondiagonal and scaled diagonal parts monotonically decay with increasing temperature.

\subsubsection*{Comparison with superconducting density functionals}

Within the Kohn-Sham Bogoliubov-de Gennes framework~\cite{Oliveira1988,Luders2005}, superconducting kernels have been derived either through the Sham-Schl\"uter connection~\cite{Schmidt2019,Sanna2020} or by differentiating the exchange-correlation free energy obtained from a superconducting generalization~\cite{Luders2005,Marques2005} of G\"orling-Levy perturbation theory~\cite{Gorling1993}. Although the normal density matrix then partially depends on the anomalous density, when the external normal potential is local and spin independent $V_{\sigma}({\bf r},{\bf r}')=V({\bf r},{\bf r}')\propto\delta({\bf r}-{\bf r}')$, the second-order derivative with respect to the latter at the normal state adds nothing to the SCRDMFT value under reasonable assumptions: 
\begin{eqnarray}
  \left.\frac{\delta^2 \mathcal{F}^{\rm SCDFT}}{\delta \chi^{\ast}\delta \chi}\right|_{\chi=0}=\left.\frac{\delta^2 \mathcal{F}^{\rm SCRDMFT}}{\delta \chi^{\ast}\delta \chi}\right|_{\chi=0}
  .
  \label{eq:DFT-RDMFT}
\end{eqnarray}
See Appendix~\ref{app:DFT-RDMFT} for the assumption and proof. For the present uniform system $V_{\sigma}({\bf r},{\bf r}')=0$ and we can therefore legitimately compare the free-energy curvatures from the two theories to see if the functionals well approximate the exact ME behavior.
\begin{figure}[t]
  \begin{center}
    \includegraphics[width=\columnwidth]{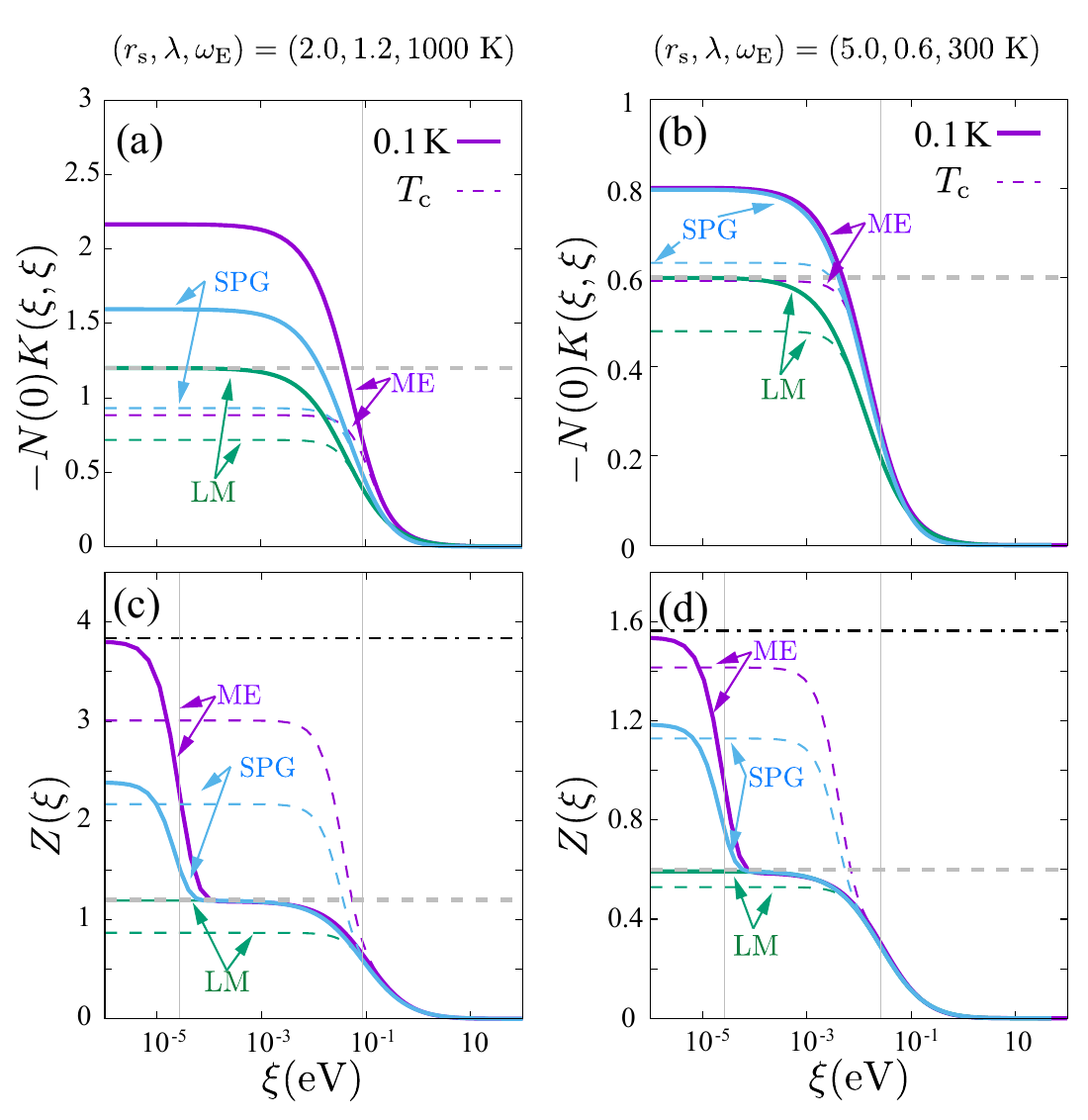}
  \end{center}
  \caption{Comparison of the kernels derived from the curvature (purple) with those of the SCDFT functionals LM2005 (green) and SPG2020 (blue), at $T=0.1$~K and at the ME $T_{\rm c}$. (a),(b) $-N(0)K(\xi,\xi)$; (c),(d) $Z(\xi)$, defined by Eq.~(\ref{eq:ZK}). The horizontal lines indicate $\lambda$ in (a),(b) and $(1+\lambda)^2-1$ and $\lambda$ in (c),(d), and the vertical lines $\omega_{\rm E}$ and $\pi T$.}
  \label{fig:Kdiag_Z_T_vs_SCDFT}
\end{figure}

The diagonal and nondiagonal parts $\mathcal{K}^{\rm d}_{\bf k}$ and $\mathcal{K}^{\rm nd}_{{\bf k}{\bf k}'}$ calculated above can be directly compared with the exchange-correlation kernels in the SCDFT~\cite{Luders2005,Marques2005,Sanna2020}. Let $\xi_{\rm KS}({\bf k})$ be the normal-state eigenvalue of the reference KS system. By introducing modified functionals $Z$, $K$ by
\begin{eqnarray}
  \hspace{-10pt}\mathcal{K}^{\rm d}_{\bf k}\!=\!\frac{1+Z_{\bf k}}{g_{\beta}(\xi_{\rm KS}({\bf k}))}, \ \mathcal{K}^{\rm nd}_{{\bf k}{\bf k}'}=K_{{\bf k}{\bf k}'}
  \label{eq:ZK}
\end{eqnarray}
and relating $\chi$ to the anomalous KS potential $\Delta$
\begin{eqnarray}
  \Delta_{\bf k}=\frac{\chi({\bf k})}{g_{\beta}(\xi_{\rm KS}({\bf k}))},
\end{eqnarray}
the linear problem $\mathcal{K}\chi=0$ is translated to the equation for $\Delta$ 
\begin{eqnarray}
  \Delta_{\bf k}=-Z_{\bf k}\Delta_{\bf k}-\sum_{{\bf k}'}K_{{\bf k}{\bf k}'}g_{\beta}(\xi_{\rm KS}({\bf k}'))\Delta_{{\bf k}'}
  .
\end{eqnarray}
This form is identical to the SCDFT (or SCRDMFT) gap equation~\cite{Luders2005,Schmidt2019} and is understood to be the gap equation that exactly reproduces the anomalous density at the ME level. 

We take two major sets of functionals constructed with reference to the ME theory with the static screened Coulomb approximation; LM2005~\cite{Luders2005,Marques2005} and SPG2020~\cite{Sanna2020}. We have recently assessed the accuracy of $T_{\rm c}$ calculation with those sets for the uniform electron model~\cite{Akashi2026}. The results for the present two cases are summarized in Table~\ref{tab:Tc}. Compared with the ME result, LM2005 generally yields smaller $T_{\rm c}$ values, especially when the Coulomb interaction is considered. SPG2020 gives us very accurate results, but its accuracy appreciably declines when the static Coulomb interaction is included and $\lambda$ is large. Through the current comparison we aim to pin down the origin of those deficits. 

\begin{figure}[t]
  \begin{center}
    \includegraphics[width=\columnwidth]{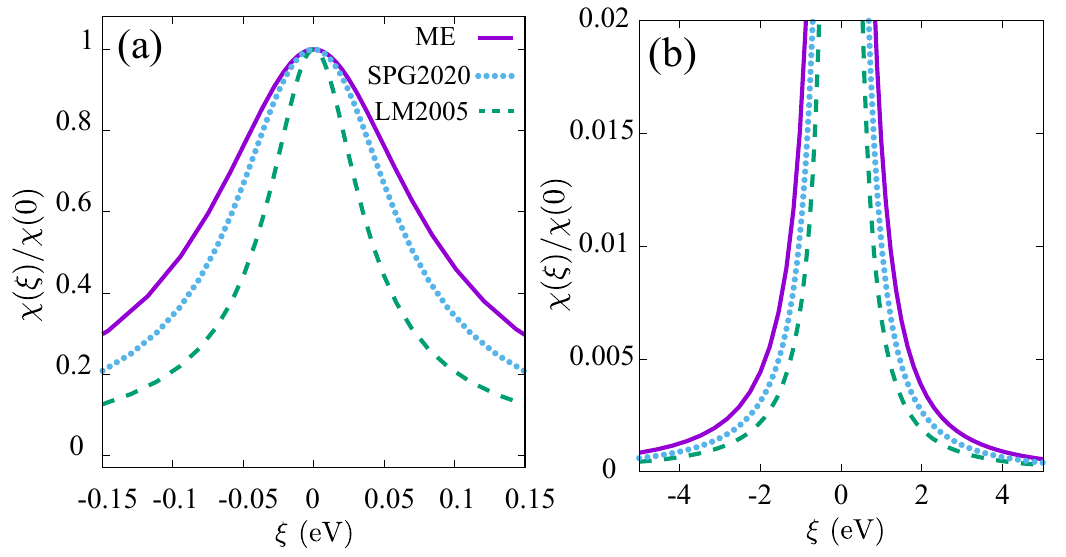}
  \end{center}
  \caption{The eigenmodes $\chi(\xi)/\chi(0)$ with the lowest eigenvalues at the common ME $T_{\rm c}$ (Table~\ref{tab:Tc}), for $r_s=2.0$, $\lambda=1.2$, and $\omega_{\rm E}=1000$~K without the Coulomb interaction. The present result (ME, purple) is compared with the eigenmodes derived from the SCDFT gap equation with LM2005 (green) and SPG2020 (blue) at the same temperature. (a) Low-energy region; (b) wider energy range.}
  \label{fig:chi_vs_SCDFT}
\end{figure}

We compare $Z$ and $K$ calculated by Eq.~(\ref{eq:ZK}) with the SCDFT counterparts, the former of which are labeled with superscript ``ME''. The KS eigenenergy $\xi_{\rm KS}({\bf k})$ is then equal to the noninteracting value $\xi({\bf k})$, since the density is uniform. Since both SCDFT functional sets treat the screened static Coulomb interaction as direct term, we here compare only the phonon-induced parts. Fig.~\ref{fig:Kdiag_Z_T_vs_SCDFT}(c) and (d) show the diagonal part $Z$ at different temperatures $T=0.1$~K and $T_{\rm c}$ for the two cases. $Z$ has a component within a tiny energy region $|\xi|\lesssim \pi T$ that widens upon increase of the temperature. This significant temperature dependence has been found in Ref.~\cite{Luders2005}: In developing LM2005 functional this component has been subtracted to satisfy an empirical condition $Z(0)\sim \lambda$, whereas SPG2020 kept it. From the formulation of $Z^{\rm ME}$, we observe this component originates from the factor $g_{\beta}(\xi({\bf k}))/g_{\beta}(\xi_{\lambda}({\bf k}))$, which is needed to translate the diagonal $\mathcal{K}^{\rm d}$ to the Kohn-Sham $Z^{\rm ME}$. In the low-energy limit $\xi\rightarrow 0$ we have seen that $Z^{\rm ME}\rightarrow (1+\lambda)^2 -1$. LM2005 and SPG2020 yield the limiting values of $\lambda$ and $2\lambda$, respectively. Notably, SPG2020 correctly reproduces the exact ME behavior $\sim 2\lambda$ at small $\lambda$. The equal-energy value of $K$ is plotted in panels (a) and (b). LM2005 has been designed so that $-N(0)K(0,0)\sim \lambda$ whereas SPG2020 is fine-tuned so that $-N(0)K(0,0)\sim 1.33\lambda$ through a model fitting. The ME $K$ shows that the accurate value should be larger. For the weak-coupling case $\lambda=0.6$ SPG2020 results agree well with ours whereas for $\lambda=1.2$ the accuracy declines. We therefore conclude that the practical accuracy of SPG2020 in calculating $T_{\rm c}$ has different reasons in weak and strong coupling regimes: In the former this set indeed captures well the ideal ME behavior, whereas for the latter the success is partially due to a cancellation of the underestimated $Z$ and $K$, whose drawback may become relevant when we incorporate the static Coulomb interaction. Figure~\ref{fig:chi_vs_SCDFT} shows the lowest eigenmodes at the ME value of $T_{\rm c}$ for the two functionals for the strong-coupling case without the screened Coulomb interaction. Both functionals yield accurate $T_{\rm c}$ in this setting (Table~\ref{tab:Tc}), but their resulting eigenmodes of $\chi(\xi)$ exhibit narrower spreads than the accurate ME case. The discrepancies indicate the incorrect curvature landscapes of the universal functional $\mathcal{F}$ with the two SCDFT approximations, whose drawback becomes significant when the direct Coulomb term is considered and results in inaccurate $T_{\rm c}$, since the reduction of the Coulomb repulsion relies on the pair amplitude extending beyond $\omega_{\rm E}$.

In the construction of LM2005 and SPG2020, $Z_{\bf k}$ has been symmetrized with respect to $\xi({\bf k})$ to cancel a numerically diverging antisymmetric component by construction. The asymmetric DOS effect~\cite{Pickett1980,Pickett1982} is thus neglected. The ME $Z(\xi)$, being free from the symmetrizing approximation, indeed has a nonzero antisymmetric component and did not suffer from the diverging behavior unlike the SCDFT studies~\cite{Luders2005,Akashi2013}. The contribution to total $Z(\xi)$ was less than 0.5\% of $Z(0)$ in the current cases, which supports the common expectation that in various nearly uniform metallic systems the symmetrizing approximation is accurate~\cite{Schrieffer-textbook}. We found that the component exhibits a pronounced dependence on $k_{\rm D}$, which is briefly discussed in Appendix~\ref{app:Z_asym}. Analysis of systems hosting significant asymmetry~\cite{Akashi2013} is left for future studies.

\section{Discussion and Conclusions}\label{sec:summary}
In this paper, we derived a KS-free formula of the universal anomalous free-energy curvature functional in the SCRDMFT calculable only using the normal-state Green's function and pairing vertex. Using the formula, we demonstrated the calculation of the curvature that exactly corresponds to the ME self-energy approximation for the simple uniform electron model. Solving the eigenproblem using the calculated curvature was shown to reproduce the ME value of $T_{\rm c}$. The obtained curvature was transferred to evaluate the accuracy of the published approximations in the SCDFT, by which we traced the underestimation of $T_{\rm c}$ relative to ME predictions~\cite{Akashi2026} to the underestimated diagonal and nondiagonal kernels and the narrower critical modes, which may be the cause of the underestimations of the experimental $T_{\rm c}$ values occasionally reported in the SCDFT applications~\cite{Errea2020,Troyan2021,Pellegrini2023,Semenok2026}.

The current formalism constitutes a useful example that addresses the fundamental question how the Green's function theory is related to RDMFT. Seen from the latter, the Green's function and related quantities are hidden intermediate variables. They are implicitly optimized in response to the external field through the variational problem and in turn affect the output reduced density matrix. Around $\chi=0$, this mechanism determining the curvature is formally well represented in the closed form by the Schur complement. In this representation, the retardation effect is carried entirely by the frequency-relaxation term of the Schur complement: with a frozen frequency profile the phonon-mediated kernel reduces to the static coupling $\lambda$, whereas the relaxation of the profile at fixed $\chi$ enhances the effective pairing beyond it. This offers a view of retardation complementary to the conventional one based on the renormalization of the Coulomb repulsion into $\mu^{\ast}$ (Refs.~\cite{Morel-Anderson,AllenDynes1975}).

Two interesting future directions are in order: (i) Better SCDFT or SCRDMFT approximations for the ME physics may be built. In the current assessment, our curvature calculations used the normal interacting Green's function converged by the Dyson equation and therefore the required computational cost was as expensive as the usual ME calculation. We have nevertheless seen the quick convergence with respect to the number of basis functions for the frequency profile. Analyzing the mathematical structure of Eq.~(\ref{eq:main}) would yield sparser, calculable approximations for the curvature that may be used in the SCDFT gap equation. (ii) The current closed formalism may also be applied to other symmetry-breaking phenomena. Extensions to include other ordering instabilities such as spin and charge orders could provide a microscopic framework for studying interplay of multiple order parameters that emerges in strongly correlated systems~\cite{Fradkin2015}.

\section*{Acknowledgment}
This work was supported by JSPS KAKENHI Grant Numbers 23K03313 and 26K21730 from Japan Society for the Promotion of Science (JSPS). Some of the calculations were performed at the Supercomputer Center in ISSP, the University of Tokyo.

\section*{AI Use Disclosure}
The author developed the central idea of this work through discussions with generative AI tools, primarily GPT-6.x Sol and GPT-6.x Astra (OpenAI) and Claude Opus 5.x (Anthropic). These tools assisted with preliminary mathematical derivations, literature searches, code development, numerical analysis, and manuscript preparation. The author examined, modified, and simplified the derivations, designed the numerical approach, directed its implementation, and interpreted the results. The numerical implementation was validated by comparing the calculated transition temperatures with those obtained by directly solving the linearized Migdal-Eliashberg equation. The author determined the scientific narrative and structure of the manuscript and developed the text through iterative exchanges with AI tools, substantially rewriting and refining successive drafts. The author takes full responsibility for the final content of the manuscript.

\appendix

\section{Proof of the invariance of Eq.~(\ref{eq:main}) under basis transformation}\label{app:invariance}
We apply the transformation $R\rightarrow R+VC$ and $V\rightarrow VM$ to Eq.~(\ref{eq:main}):
\begin{eqnarray}
  A_{00}&\rightarrow& \left(R^{\dagger}+C^{\dagger}V^{\dagger}\right)\mathcal{A}\left(R+VC\right)\nonumber \\
  &=& A_{00}+C^{\dagger}A_{c0}+A_{0c}C+C^{\dagger}A_{cc}C,\nonumber\\
  A_{0c}&\rightarrow& \left[A_{0c}+C^{\dagger}A_{cc}\right]M, \nonumber\\
  A_{c0}&\rightarrow& M^{\dagger}\left[A_{c0}+A_{cc}C\right], \nonumber\\
  A_{cc}^{-1}&\rightarrow&M^{-1}A_{cc}^{-1}\left(M^{\dagger}\right)^{-1}. \nonumber
\end{eqnarray}
Using all those, we immediately obtain $A_{00}-A_{0c}A_{cc}^{-1}A_{c0}\rightarrow A_{00}-A_{0c}A_{cc}^{-1}A_{c0}$. Note that this invariance originates from the invariance of more general Schur complement Eq.~(\ref{eq:Schur}) for whatever operator $\mathcal{O}$.

\section{Proof of Eq.~(\ref{eq:DFT-RDMFT})}\label{app:DFT-RDMFT}
The physical free energy functional in the SCDFT is related to that in SCRDMFT by
\begin{eqnarray}
  \mathcal{F}^{\rm SCDFT}[n,\chi]&=&\min_{\gamma'}\mathcal{F}^{\rm SCRDMFT}[n,\gamma',\chi]
  \\
  &\equiv& \mathcal{F}^{\rm SCRDMFT}[n,\gamma'[n,\chi],\chi]
  \label{eq:F-SCDFT}
\end{eqnarray}
where $\gamma'$ represents the part of the normal density matrix that is not attributed to the density $n$. The partial density matrix $\gamma'$ is varied within the range the ensemble $N$-representability holds and it is compatible with the fixed $n$ and $\chi$. The first equality is trivially derived using the constrained-search expression of $\mathcal{F}^{\rm SCRDMFT}$ in Eq.~(36) in Ref.~\cite{Schmidt2019}. Assuming that the minimizer lies in the relative interior of the set of admissible $\gamma'$, the function $\gamma'[n,\chi]$ is determined by the stationary condition
\begin{eqnarray}
  \left.\frac{\delta \mathcal{F}^{\rm SCRDMFT}[n,\gamma',\chi]}{\delta \gamma'}\right|_{\gamma'=\gamma'[n,\chi]}=0
  .
  \label{eq:gamma-stat}
\end{eqnarray} 
This condition is satisfied by the physical normal state when the external potential is local and spin independent, since $\delta\mathcal{F}^{\rm SCRDMFT}/\delta\gamma'$ equals minus the nonlocal part of $V_\sigma$. Below, we use the property that (I) $\mathcal{F}^{\rm SCRDMFT}$ is invariant under the gauge transformation $\chi\rightarrow e^{i\theta}\chi$, which follows from the particle-number conservation of Hamiltonian $h$. We also assume that (II) at fixed $n$, it is twice continuously differentiable in $(\gamma', \chi,\chi^{\ast})$ around the normal-state solution $\gamma'=\gamma'[n,\chi=0]$ and the Hessian $\delta^2 \mathcal{F}^{\rm SCRDMFT}/\delta \gamma'\delta\gamma'$ is invertible on the space of admissible \(\gamma'\) variations at that solution. Here and hereafter we omit the variables $({\bf r},{\bf r}')$ of $\chi,\chi^{\ast}$ and $\gamma'$ for simplicity, assuming that appropriate contractions are taken when the quantities are multiplied. Let also $\mathcal{F}^{\rm SCRDMFT}\equiv\tilde{\mathcal{F}}$ in this appendix.

Taking the first-order derivative of both sides of Eq.~(\ref{eq:F-SCDFT}) in $\chi$, we have
\begin{eqnarray}
  &&\frac{\delta \mathcal{F}^{\rm SCDFT}}{\delta \chi}=\left.\frac{\delta \tilde{\mathcal{F}}}{\delta \chi}\right|_{\gamma'=\gamma'[n,\chi]}\nonumber \\
  && \hspace{20pt}+\left.\frac{\delta \tilde{\mathcal{F}}}{\delta \gamma'}\right|_{\gamma'=\gamma'[n,\chi]}\frac{\delta \gamma'}{\delta \chi}.
  \label{eq:1stderiv}
\end{eqnarray}
Note that from assumption (II), the implicit function theorem guarantees that $\gamma'[n,\chi]$ is uniquely defined and differentiable in the vicinity of $\chi=0$, with 
\begin{eqnarray}
  \frac{\delta \gamma'}{\delta \chi}
  =-\left(\frac{\delta^2 \tilde{\mathcal{F}}}{\delta \gamma' \delta \gamma'}\right)^{-1}\frac{\delta^2 \tilde{\mathcal{F}}}{\delta \gamma' \delta \chi}.
  \label{eq:delgamma_delchi}
\end{eqnarray}
Applying Eq.~(\ref{eq:gamma-stat}) to Eq.~(\ref{eq:1stderiv}), we immediately obtain
\begin{eqnarray}
  \frac{\delta \mathcal{F}^{\rm SCDFT}}{\delta \chi}=\left.\frac{\delta \tilde{\mathcal{F}}}{\delta \chi}\right|_{\gamma'=\gamma'[n,\chi]}.
\end{eqnarray}
Taking next the derivative with respect to $\chi^{\ast}$ and inserting the counterpart of Eq.~(\ref{eq:delgamma_delchi}) for $\chi^{\ast}$, we get 
\begin{eqnarray}
  &&\frac{\delta^2 \mathcal{F}^{\rm SCDFT}}{\delta \chi^{\ast}\delta\chi}=\left.\frac{\delta^2 \tilde{\mathcal{F}}}{\delta \chi^{\ast}\delta \chi}\right|_{\gamma'=\gamma'[n,\chi]}\nonumber \\
  && \hspace{10pt}-\left.\frac{\delta^2 \tilde{\mathcal{F}}}{\delta \chi \delta \gamma'}\right|_{\gamma'=\gamma'[n,\chi]}\!\!\left(\frac{\delta^2 \tilde{\mathcal{F}}}{\delta \gamma' \delta \gamma'}\right)^{-1}\left.\frac{\delta^2 \tilde{\mathcal{F}}}{\delta \gamma' \delta \chi^{\ast}}\right|_{\gamma'=\gamma'[n,\chi]}.
  \nonumber \\
  \label{eq:2ndderiv}
\end{eqnarray}

From property (I), we have
\begin{eqnarray}
  \tilde{\mathcal{F}}[n,\gamma',\chi]=\tilde{\mathcal{F}}[n,\gamma',-\chi].
\end{eqnarray}
Taking the derivative $\delta^2/\delta\gamma'\delta\chi$ (and likewise $\delta^2/\delta\gamma'\delta\chi^{\ast}$) and inserting $\gamma'=\gamma'[n,\chi]$ and $\chi=0$, we get 
\begin{eqnarray}
  \left.\frac{\delta^2 \tilde{\mathcal{F}}}{\delta\gamma'\delta\chi}\right|_{\substack{\gamma'=\gamma'[n,0]\\\chi=0}}= -\left.\frac{\delta^2 \tilde{\mathcal{F}}}{\delta\gamma'\delta\chi}\right|_{\substack{\gamma'=\gamma'[n,0]\\\chi=0}}=0
  .
\end{eqnarray}
Substituting this result into Eq.~(\ref{eq:2ndderiv}), we obtain
\begin{eqnarray}
  \left.\frac{\delta^2 \mathcal{F}^{\rm SCDFT}}{\delta \chi^{\ast}\delta\chi}\right|_{\chi=0}=\left.\frac{\delta^2 \tilde{\mathcal{F}}}{\delta \chi^{\ast}\delta\chi}\right|_{\chi=0}
\end{eqnarray}
at physical solution $\gamma'=\gamma'[n,\chi=0]$.

\begin{figure}[b]
  \begin{center}
    \includegraphics[width=\columnwidth]{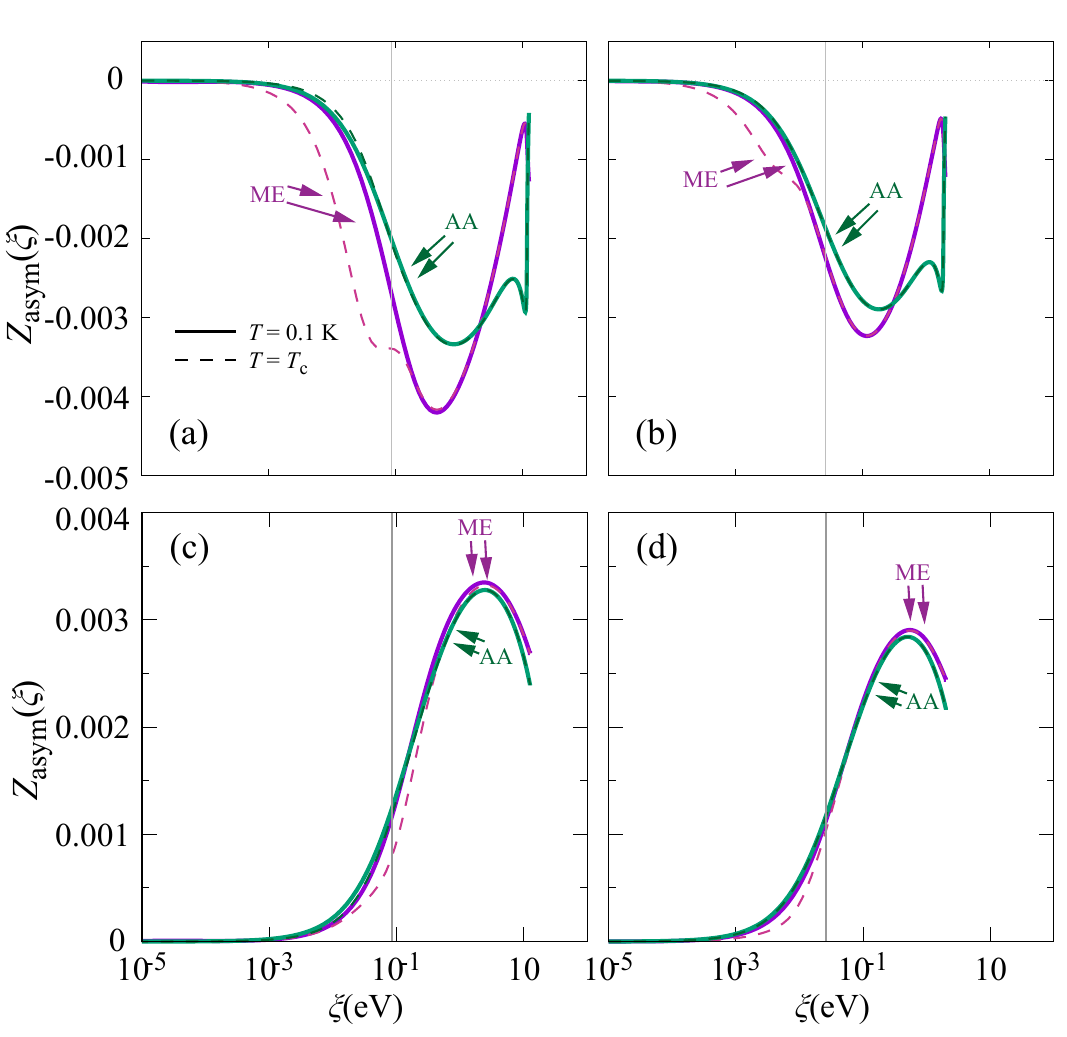}
  \end{center}
  \caption{Antisymmetric component of the diagonal kernel, $Z_{\rm asym}(\xi)$ [Eqs.~(\ref{eq:ZK}) and (\ref{eq:Zasym})], without the Coulomb interaction, calculated at $T=0.1$~K and at the ME $T_{\rm c}$. The exact ME result (purple) is compared with the AA2013 functional (green); solid and dashed curves correspond to $T=0.1$~K and $T_{\rm c}$, respectively. (a),(b) $k_{\rm D}=2^{1/3}k_{\rm F}$; (c),(d) $k_{\rm D}=2.5k_{\rm F}$. Left: $r_s=2.0$, $\lambda=1.2$, and $\omega_{\rm E}=1000$~K; right: $r_s=5.0$, $\lambda=0.6$, and $\omega_{\rm E}=300$~K. The vertical lines indicate $\omega_{\rm E}$.}
  \label{fig:Zasym_T_vs_SCDFT}
\end{figure}
\section{Antisymmetric component of $Z(\xi)$}\label{app:Z_asym}
The antisymmetric component of $Z$ is defined by
\begin{eqnarray}
  Z_{\rm asym}(\xi)&=&\frac{Z(\xi)\!-\!Z(-\xi)}{2}.
  \label{eq:Zasym}
\end{eqnarray}
We plot $Z_{\rm asym}(\xi)$ in Fig.~\ref{fig:Zasym_T_vs_SCDFT} calculated by the current method. Also, we plot $Z_{\rm asym}(\xi)$ calculated from $Z(\xi)$ formulated in Ref.~\cite{Akashi2013}, labeled as AA2013, by which the author has attempted to recover the asymmetry effect upon LM2005. 

The ME results show significant dependence on the Debye wavenumber $k_{\rm D}$, although it did not make an appreciable difference in quantities addressed in the main text like $T_{\rm c}$ and $\chi$. The sign of $Z_{\rm asym}(\xi)$ was reversed, depending on $k_{\rm D}=2^{1/3}k_{\rm F}$ or $2.5k_{\rm F}$. In the former case $Z_{\rm asym}(\xi)$ increased in magnitude at low energies by increasing the temperature, whereas in the latter it slightly declined. The relation between $k_{\rm D}$ and the Fermi surface geometry might be the cause of this difference. The AA2013 form successfully reproduced the overall $\xi$ dependence, but the agreement is worse in the case of $k_{\rm D}=2^{1/3}k_{\rm F}$ than $2.5k_{\rm F}$. Also, the temperature dependence is weaker than ME, which may be due to the subtraction of the low-energy temperature dependent part similar to LM2005. Note that the whole $Z$ of AA2013 is, compared with ME, as inaccurate as LM2005 since it carries the incorrect limiting behavior $Z\sim \lambda$.

\bibliography{reference}

\end{document}